\documentclass[journal]{IEEEtran}
\usepackage{amsmath,amsfonts}
\usepackage{algorithmic}
\usepackage{algorithm}
\usepackage{array}
\usepackage{textcomp}
\usepackage{stfloats}
\usepackage{url}
\usepackage{verbatim}
\usepackage{graphicx}
\usepackage{balance}
\usepackage[hidelinks]{hyperref}
\usepackage{cleveref}
\usepackage{dsfont}
\usepackage{color}
\usepackage{cite}
\usepackage[caption=false,font=footnotesize]{subfig}
\usepackage{mathtools, cuted}

\usepackage{microtype}
\usepackage{multicol}
\usepackage{booktabs}

\usepackage{amsmath}
\usepackage{amssymb}
\usepackage{mathtools}
\usepackage{amsthm}
\usepackage{kotex}

\newtheorem{theorem}{Theorem}
\DeclareMathOperator{\E}{\mathbb{E}}

\newcommand{\softmax}{{\textrm{softmax}}}

\begin{document}
\title{Neural Joint Quantization for Stereo Image Compression}
\author{
  Hansung Choi and Daewon Seo
    \thanks{(\textit{Corresponding author: Daewon Seo}.)}
    \thanks{The authors are with the Electrical Engineering and Computer Science, DGIST, Daegu 42988, South Korea (e-mail: \{hansungchoi, dwseo\}@dgist.ac.kr).}
}

\maketitle

\begin{abstract}
Existing neural compression methods for stereo images first extract the left and right view features and independently quantize them. The resulting quantized features are then jointly entropy-coded by exploiting their statistical dependency. However, the features still contain redundant information because independent quantization does not exploit inter-view feature correlations. To address this issue, we propose a joint quantization framework for stereo image compression. In our framework, the left and right features are merged into a properly designed single total feature via joint processing. Then, the quantization is applied to that total feature, rather than to each feature independently. The quantized total feature is entropy coded for storage. During decoding, the left and right feature extractors recover the view-specific features, which are then used to reconstruct the stereo image pair. Our contribution is the proposal of a joint quantization framework based on feature merging and feature extraction blocks. By applying our blocks, any previous neural compression models for single or stereo images can be transformed into our joint quantization framework. When nine neural compression models are transformed into joint quantization models, the stereo image compression performance always improves significantly on four stereo image datasets. The codes will be available at https://github.com/hansung-choi/NJQ.
\end{abstract}


\section{Introduction}
Stereo images provide two complementary views of the same scene captured from slightly different viewpoints. Since each view observes the scene from a different perspective, corresponding objects exhibit inter-view disparities that encode valuable geometric information. The resulting inter-view disparity enables accurate estimation of scene depth and object geometry. Consequently, stereo images achieve better and more robust performance than monocular images on a wide range of $3$D scene understanding tasks, making them a key component of autonomous driving, AR/VR, and smart factories~\cite{xiao2026enhanced,peng2025binocular,wan2025rsbpose,liu2026integrating,wang2024h2gformer}.

As stereo images become  more widely adopted in real-world applications, efficiently storing them has become increasingly important. The most straightforward method is to compress the left and right images separately with traditional single-image compression techniques such as JPEG, JPEG$2000$, and BPG. In this framework, an image is transformed into latent features via a pre-defined analysis transform such as the discrete cosine transform~\cite{wallace1992jpeg} or the wavelet transform~\cite{taubman2002}. The latent features are then quantized to fit the storage constraint. The distribution of the quantized features is estimated by an entropy model, and based on this distribution, the quantized values are converted into binary bits by arithmetic coding. When the stored image is needed, the quantized features are recovered from the binary bits by entropy decoding with the same entropy model, and the reconstructed image is then obtained via a synthesis transform, the inverse process of the analysis transform. Through these processes, an image can be stored in a small storage space while maintaining its quality. These transform-based codecs have served as the foundation of image compression for decades.

However, after several decades of advances in these rule-based traditional approaches, further improving hand-crafted rule designs has become much more difficult. To address this issue, deep learning based end-to-end optimization approaches have emerged for image compression~\cite{balle2017end,balle2021nonlinear}. Unlike the manual block-wise design and optimization of the traditional approaches, deep learning based approaches optimize the entire compression scheme in an end-to-end manner by updating the transform and entropy model parameters to fit the image distribution. As a result, image compression performance has improved rapidly in recent years, driven by the development of neural network based transforms and entropy models~\cite{cheng2020learned,zou2022devil,he2022elic,liu2023learned,li2025learned}.

Existing neural compression methods for a single image show an excellent ability to reduce the intra-view redundancy within each image. However, in stereo image pairs, since the left and right images share many overlapping regions, the inter-view redundancy between the two images should also be eliminated. To achieve this, early neural compressions for stereo images compress one view first and then compress the other view conditioned on the compressed view~\cite{deng2021deep,wodlinger2022sasic,zhai2022disparity,deng2023masic}. This approach reduces the inter-view redundancy to some extent. More recent methods further improve compression by enabling bidirectional interactions between the left and right view features, allowing each view to utilize information from the other~\cite{liu2024bidirectional,lei2022deep}.

Unlike encoding, decoding, and entropy modeling, where interactions between the two views have been extensively studied~\cite{wodlinger2022sasic,wodlinger2024ecsic,liu2024bidirectional}, the quantization, where information loss occurs, is still performed separately on each view's latent representation without considering the other. As a result, quantization fails to efficiently exploit inter-view correlations. In this paper, we analyze this performance loss caused by separate quantization on a correlated Gaussian source. We find that the existing separate quantization stores a redundant dimension that is unnecessary for satisfying the distortion constraint.

To avoid storing such redundant dimensions, we propose a joint quantization framework. In our framework, the left and right features are merged into a single total feature, which is then quantized. Since quantization is indeed lossy compression of the latent features, quantizing a single total feature performs lossy compression jointly over the two views, reducing redundant dimensions and improving compression performance. The quantized total feature is then entropy coded to be stored. When the reconstructed images are needed, left and right feature extractors recover the left and right features from the stored quantized total feature, and the recovered features are used to reconstruct the left and right images. Importantly, our framework is modular: It modifies only the quantization stage, while the encoders, the decoders, and the entropy models of existing neural compressors can be reused as they are. Hence, any previous neural compression model can be upgraded into a joint quantization model by inserting our blocks.

To realize our proposed joint quantization framework, we design a cross-attention-based feature-merging block and view-specific feature extractors. Before merging left and right features into a single total feature, they must first be aligned so that highly correlated features can be effectively merged. Thus, our feature-merging block consists of two steps: cross-attention-based feature matching and joint feature processing. In the cross-attention-based feature matching step, left and right feature correlations are enhanced via horizontal-wise cross attention. The horizontal-wise cross attention restricts the cross attention only to the horizontal direction, making the cross attention mechanism lightweight by significantly reducing the attention region. Since stereo images are captured by horizontally displaced cameras, restricting the cross attention only to the horizontal direction sufficiently enhances the feature qualities.

After applying cross attention, the attention scores of cross attention are used to identify the detailed and exact correlations between the left and right features. Based on this estimation, left and right features are concatenated by aligning their spatial coordinates so that left and right features are highly correlated in the same spatial coordinate. Our feature matching requires no extra computational resources except for averaging the cross-attention scores, whose cost is marginal. Moreover, we demonstrate that our cross-attention-based feature matching is especially effective on complex outdoor scenes, where it outperforms the previous matching method based on mean-squared error (MSE)~\cite{wodlinger2022sasic,huang2023learned,wodlinger2024ecsic,xia2025fcanet}.

In the joint processing step, the matched and concatenated features are jointly transformed into a single total feature. To achieve successful feature transformation, two requirements must be satisfied. First, although left and right features are matched in the previous step, the correlations also exist for neighboring features in some sense. Thus, a large receptive field is needed to capture these correlations. Secondly, detailed left and right feature information should be preserved during joint processing. To satisfy these requirements, we design a U-net-based joint processor. The effectiveness of the proposed design is validated through an ablation study, where it significantly outperforms the vanilla implementation. Since view-specific feature extractors also require large receptive fields and preserving detailed information to restore view-specific information, the same U-net-based structure is used for both left and right features. In an ablation study, we also show that stereo images cannot be successfully reconstructed without feature extractors. 

Owing to the modularity of our framework, any previous single or stereo image compression model can be transformed into a joint quantization model simply by inserting our feature-merging block and feature extractors. When nine neural compression models~\cite{cheng2020learned,zou2022devil,he2022elic,liu2023learned,li2025learned,wodlinger2022sasic,zhang2023ldmic,wodlinger2024ecsic,liu2024bidirectional}, ranging from early to recent ones, are transformed into joint quantization models, the stereo image compression performance always improves significantly on four stereo image datasets.

The contributions of this paper are summarized as follows.
\begin{itemize}
    \item Although existing neural compression methods for stereo images jointly process the two views to reduce inter-view redundancy, the quantization, where information loss occurs, is still performed separately on each view's latent representation without considering the other. Through an analysis on a correlated Gaussian source, we analytically show that joint quantization strictly outperforms separate quantization by eliminating a redundant dimension while satisfying the same distortion constraints.

    \item Our joint quantization framework merges the left and right features into a single total feature, jointly quantizes it, and recovers the two views from the quantized total feature. To enable this framework on real stereo image data, we develop a feature-merging block and view-specific feature extractors.

    \item Our feature merging and feature extraction blocks are modular: They plug into any existing neural compression model while reusing its encoders, decoders, and entropy model. Based on this modularity, we extend nine neural compression models into joint quantization models, ranging from early to recent ones. After extension, the stereo image compression performance always improves significantly on four stereo image datasets.
\end{itemize}

The remaining part of this paper is organized as follows. Section~\ref{sec:related_work} reviews existing stereo image compression methods and analyzes, on a toy example, the advantage of joint quantization over the separate quantization. Section~\ref{sec:proposed method} presents our neural joint quantization framework, including the proposed feature-merging block and view-specific feature extractors. Section~\ref{sec:experiment} reports the experimental results, including the rate-distortion comparison, the complexity analysis, and the ablation study. Finally, Section~\ref{sec:conclusion} concludes the paper and discusses the extension to general multi-source compression.

\section{Related Work and Example} \label{sec:related_work}
\begin{figure*}[t]
    \centering
    \subfloat[Existing stereo image compression scheme.]{
        \includegraphics[width=0.63\linewidth]{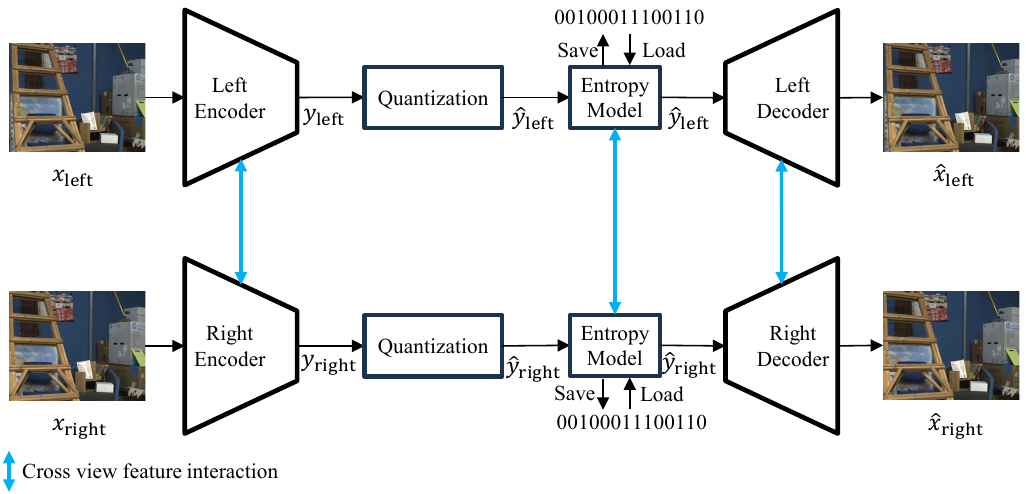}
        \label{fig:existing_scheme}
    }

    \subfloat[Proposed joint quantization framework.]{
        \includegraphics[width=1.0\linewidth]{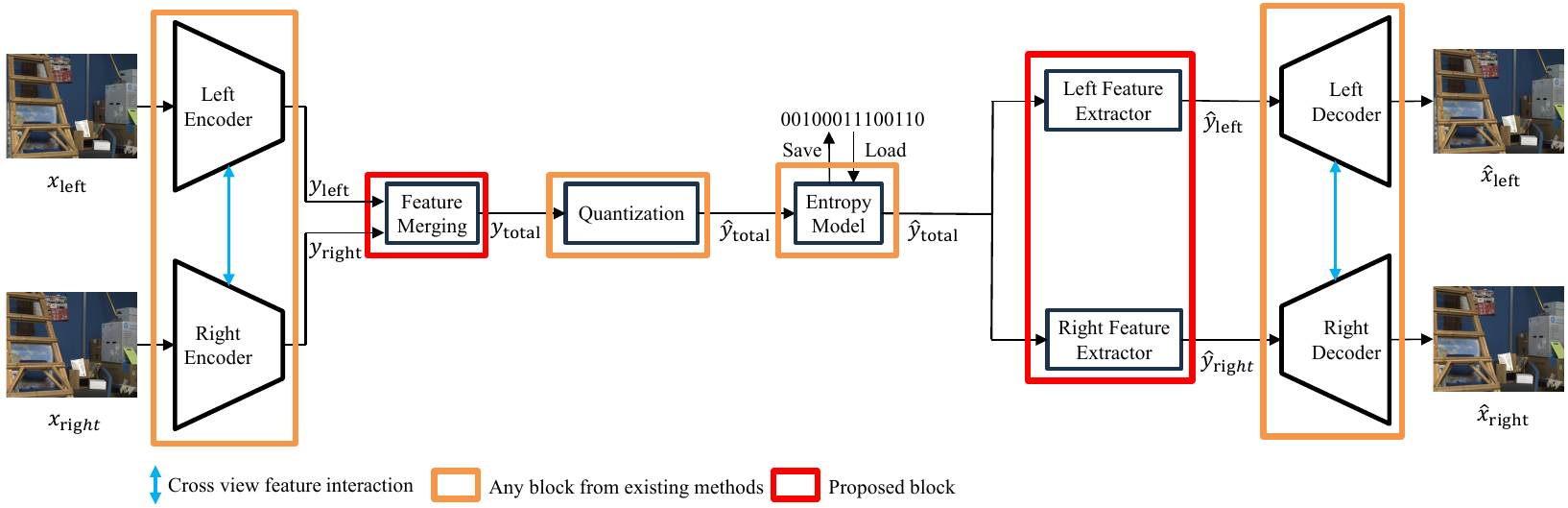}
        \label{fig:proposed_framework}
    }
    \caption{(a) The existing stereo image compression scheme. Via cross-view feature interaction, left and right modules mutually exchange and refine their latent representations to exploit inter-view correlation and reduce stereo redundancy. However, the quantization that performs the lossy compression is applied to each latent feature separately, which incurs redundancy, so the existing scheme is not a true joint compression. (b) The proposed joint quantization framework. Via feature merging, our method removes the redundant dimension stored by separate quantization. Since previous encoders, decoders, and entropy models can be used, our proposed blocks can transform any existing methods into the joint quantization framework.}
    \label{fig:existing_stereo_source_coding}
    \vspace{-0.15in}
\end{figure*}

We consider the problem of stereo image compression, where a left image $x_{\textrm{left}} \in \mathcal{X}_{\textrm{left}} \subset [0,255]^{H \times W \times 3}$ and a right image $x_{\textrm{right}} \in \mathcal{X}_{\textrm{right}} \subset [0,255]^{H \times W \times 3}$, acquired from two horizontally separated cameras, are given. Here, $H$, $W$, and $3$ denote the height, width, and RGB color channels of the images, respectively. The images are compressed into bit representations via encoding, quantization, and entropy coding, and can be reconstructed via decoding when required. The objective is to minimize the bit rate of the compressed stereo image pair while satisfying given distortion constraints $D_{\textrm{left}}$ and $D_{\textrm{right}}$. That is, the goal is to represent the stereo images $x_{\textrm{left}}, x_{\textrm{right}}$ with the minimal total bit length so that
\begin{align*}
    \E \left[ d(X_{\textrm{left}}, \hat{X}_{\textrm{left}}) \right] &\le D_{\textrm{left}}, \\
    \E \left[ d(X_{\textrm{right}}, \hat{X}_{\textrm{right}}) \right] &\le D_{\textrm{right}},
\end{align*}
where $d(\cdot,\cdot)$ is a distortion metric.

In the following, we first review existing stereo image compression methods and then present a toy example that highlights the need for joint quantization.

\subsection{Related Work}
Learned single-image compression methods have steadily advanced the analysis and synthesis transforms and the entropy models, greatly reducing the intra-view redundancy while improving the reconstructed image quality~\cite{cheng2020learned,zou2022devil,he2022elic,liu2023learned,li2025learned}. For a stereo image pair, however, the two views share a large amount of overlapping content, and many learned stereo image compression methods have been proposed to remove this inter-view redundancy~\cite{deng2021deep,wodlinger2022sasic,zhai2022disparity,deng2023masic,wodlinger2024ecsic,liu2024bidirectional,lei2022deep}. These methods share a common structure illustrated in Figure~\ref{fig:existing_stereo_source_coding}, in which the left and right branches exchange information over three stages, i.e., the encoder, the entropy model, and the decoder.

\noindent\textbf{Encoder.} One group of methods geometrically aligns one view to the other and encodes only the residual: HESIC~\cite{deng2021deep} and MASIC~\cite{deng2023masic} warp one view onto the other with an estimated homography, and DispSIC~\cite{zhai2022disparity} replaces the rigid homography with a dense disparity map for a more accurate pixel-level warp. A second group enhances the features with learned cross-view operators instead of explicit warping: ECSIC~\cite{wodlinger2024ecsic} applies a stereo cross attention restricted to the horizontal epipolar lines, BiSIC~\cite{liu2024bidirectional} jointly processes the stacked views with 3D convolutions and bidirectional mutual attention, and BCSIC~\cite{lei2022deep} symmetrically subtracts the inter-view context obtained by a bi-directional contextual transform.

\noindent\textbf{Entropy model.} After encoding, the two latents are separately quantized and then losslessly entropy coded. Since the encoders cannot completely eliminate the inter-view redundancy, the quantized latents remain correlated, so the entropy models code them jointly to avoid storing the overlapping information twice. A common design codes the left latent first and conditions the right one on it: HESIC~\cite{deng2021deep} and MASIC~\cite{deng2023masic} predict the right latent with a conditional Gaussian mixture model, SASIC~\cite{wodlinger2022sasic} conditions the right residual latent on the left latent shifted by a per-channel horizontal offset that minimizes the mean-squared error, DispSIC~\cite{zhai2022disparity} builds aligned cross-view priors by disparity warping, and ECSIC~\cite{wodlinger2024ecsic} predicts the right-latent parameters with non-autoregressive stereo context modules. BiSIC~\cite{liu2024bidirectional} conditions each view's latent on the spatial, channel, and inter-view contexts of both views, while BCSIC~\cite{lei2022deep} augments the usual spatial context with a bi-directional inter-view prior.

\noindent\textbf{Decoder.} During reconstruction, these methods again leverage the other view, mostly by inverting the cross-view operation of the encoder: ECSIC~\cite{wodlinger2024ecsic}, BiSIC~\cite{liu2024bidirectional}, and BCSIC~\cite{lei2022deep} insert the same cross-view attention or contextual-transform blocks in the decoder, the warping-based methods re-apply the estimated homography or disparity with a dedicated cross-view enhancement module~\cite{deng2021deep,deng2023masic}, and SASIC~\cite{wodlinger2022sasic} couples its two decoder streams with stereo attention modules that warp features along the epipolar lines.

Overall, existing stereo image compression methods focus on jointly processing the two views throughout the compression pipeline to reduce inter-view redundancy. However, the quantization, where information loss occurs, is still performed separately on each view's latent representation without considering the other, preventing efficient utilization of the inherent correlation between the two views. In the next subsection, we analyze this performance loss caused by separate quantization on a toy example and show why joint quantization is needed.

\subsection{Advantage of Joint Quantization}
\label{subsec:advantage_of_joint_quantization}
To focus only on the effect of quantization, we fix the encoder and decoder blocks and analyze total bit rates under constraints on latent feature quality rather than image quality. This is justified because image reconstruction quality is determined by latent feature quality: If a framework preserves the same latent feature quality while using a lower bit rate, it can achieve the same image reconstruction quality at that lower bit rate.

Consider the common structure of existing stereo image compression systems illustrated in Figure~\ref{fig:existing_scheme}. In this framework, two latents are separately quantized to obtain $\hat{y}_{\textrm{left}}$ and $\hat{y}_{\textrm{right}}$. Note that the two encoders do not fully remove the inter-view redundancy, so the resulting quantized latent representations remain correlated. Then, the two quantized latents are jointly entropy coded to avoid saving overlapping information twice. According to information theory, the minimum bit length required to represent a random variable can be characterized by its entropy~\cite[Chapter~5]{cover1999elements}. That is, the minimum number of bits to represent $\hat{y}_{\textrm{left}}$ and $\hat{y}_{\textrm{right}}$ is given by their joint entropy $H(\hat{Y}_{\textrm{left}},\hat{Y}_{\textrm{right}})$. Hence, for given feature distortion constraints $D_{\textrm{left}}$ and $D_{\textrm{right}}$ of latent features, the framework in Figure~\ref{fig:existing_scheme} solves the following optimization problem by optimizing quantization methods to preserve qualities of latent features while using minimum bits:
\begin{align}
    \textbf{P1}: \quad \quad \quad \quad \min \quad & H(\hat{Y}_{\textrm{left}},\hat{Y}_{\textrm{right}}) \label{eq:P1} \\
    \text{subject to} \quad & \E \left[ d(Y_{\textrm{left}}, \hat{Y}_{\textrm{left}}) \right] \le D_{\textrm{left}}, \nonumber \\
    & \E \left[ d(Y_{\textrm{right}}, \hat{Y}_{\textrm{right}}) \right] \le D_{\textrm{right}}. \nonumber
\end{align}

On the other hand, consider the joint quantization framework in Figure~\ref{fig:proposed_framework}, which we propose. Instead of quantizing $y_{\textrm{left}}$ and $y_{\textrm{right}}$ separately, our method first merges them into a single latent representation $y_{\textrm{total}}$ and then quantizes it into $\hat{y}_{\textrm{total}}$. That is, a single quantizer jointly quantizes the two views, in contrast to the above framework. Similarly to the above, for given distortion constraints $D_{\textrm{left}}$ and $D_{\textrm{right}}$ of latent features, the joint quantization framework solves the following optimization problem:
\begin{align}
    \textbf{P2}: \quad \quad \quad \quad \min \quad & H(\hat{Y}_{\textrm{total}}) \label{eq:P2} \\
    \text{subject to} \quad & \E \left[ d(Y_{\textrm{left}}, \hat{Y}_{\textrm{left}}) \right] \le D_{\textrm{left}}, \nonumber \\
    & \E \left[ d(Y_{\textrm{right}}, \hat{Y}_{\textrm{right}}) \right] \le D_{\textrm{right}}. \nonumber
\end{align}

To enable our analysis, we make the following assumptions, which are commonly adopted in the literature.
\begin{itemize}
    \item Joint Gaussianity: We assume that the encoders do not completely eliminate the inter-view redundancy, and the remaining dependency follows a jointly Gaussian distribution, i.e., $Y_{\textrm{left}}$ and $Y_{\textrm{right}}$ follow Gaussian distributions as in~\cite{cheng2020learned,zou2022devil,he2022elic,liu2023learned,li2025learned,deng2021deep,zhai2022disparity,deng2023masic,liu2024bidirectional,lei2022deep}. Moreover, they are correlated~\cite{deng2021deep,zhai2022disparity,deng2023masic,liu2024bidirectional,lei2022deep}, i.e.,
    \begin{align}
    \label{eq:correlated_sources}
        (Y_{\textrm{left}},Y_{\textrm{right}}) \sim \mathcal{N}\left( \mathbf{0}, \Sigma \right) ~\text{with } \Sigma = \begin{bmatrix} 1 & \rho \\ \rho & 1 \end{bmatrix}.
    \end{align}

    \item MSE: We assume that the distortion measure is the mean-squared error (MSE), i.e., $d(z, \hat{z}) = (z - \hat{z})^2$, which is widely used to measure Gaussian source distortion~\cite[Chapter~10]{cover1999elements}.
\end{itemize}

Let $R_1(D), R_2(D)$ respectively be the minimum bit rate of \textbf{P1} and \textbf{P2} when $D_{\textrm{left}} = D_{\textrm{right}} = D$. In general, the closed forms of \textbf{P1} and \textbf{P2} cannot be presented since the cdfs of random sources, including Gaussian sources, have no closed form in general. However, numerical algorithms can solve for given $(\rho,D)$ values. Since all possible $(\rho,D)$ pairs cannot be calculated and presented, we set $1-\rho=D$, $D \ll 1$ for our analysis. This setting fits well with our considered scenario where low distortion is needed under highly correlated sources.

The entropy-constrained Lloyd-Max algorithm (ECLM) is the standard algorithm for computing optimal entropy-constrained scalar quantizers\footnote{This optimality holds in a scalar quantization sense, not in the asymptotic infinite code length regime of the classical information theory.}~\cite{chou1989entropy,gyorgy2002structure}. Thus, we can numerically solve \textbf{P1} by applying ECLM to the framework in Figure~\ref{fig:existing_scheme}. However, solving \textbf{P2} is not straightforward, as the solution depends on the feature-merging methods. We find the upper bound on \textbf{P2} by designing a specific feature-merging method, rather than finding the best feature-merging method. In the end, we will see that the optimal value of \textbf{P1}, i.e., $R_1(D)$ is larger than the upper bound on \textbf{P2}, i.e., $R_2(D)$. That is, the joint quantization framework strictly outperforms the separate quantization.

\noindent\textbf{A particular feature merging module:}
To construct a feasible feature merging module for joint quantization, we decompose the correlated pair via the Karhunen-Lo\`{e}ve transform (KLT). The KLT rotates the source onto the eigenvector basis of $\Sigma$ so that the transformed components become uncorrelated, and uncorrelated jointly Gaussian variables are independent. For our covariance matrix, the KLT components are
\begin{align*}
    Z_{1} &= \frac{Y_{\textrm{left}}+Y_{\textrm{right}}}{\sqrt{2}} \sim \mathcal{N}(0,1+\rho), \\
    Z_{2} &= \frac{Y_{\textrm{left}}-Y_{\textrm{right}}}{\sqrt{2}} \sim \mathcal{N}(0,1-\rho),
\end{align*}
where $Z_{1}$ is the common component shared by the two views and $Z_{2}$ is the differential component. With the inverse transform $Y_{\textrm{left}}=(Z_{1}+Z_{2})/\sqrt{2}$ and $Y_{\textrm{right}}=(Z_{1}-Z_{2})/\sqrt{2}$, $Y_{\textrm{left}}$ and $Y_{\textrm{right}}$ can be reconstructed. Because the KLT components are orthogonal, the per-view MSE decomposes as $\mathrm{MSE}(Y_{\textrm{left}})=\mathrm{MSE}(Y_{\textrm{right}})=\tfrac{1}{2}\big(\mathrm{MSE}(Z_{1})+\mathrm{MSE}(Z_{2})\big)$.

Consider the joint quantization that merges the two views into the common component, $Y_{\textrm{total}}=Z_{1}$, discards the differential component by setting $\hat{Z}_{2}=\E[Z_{2}]=0$, and quantizes only $Z_{1}$ since discarding $Z_{2}$ incurs $\mathrm{MSE}(Z_{2})=\mathrm{Var}(Z_{2})=1-\rho=D$ without spending any bits. In the next part, we show that quantizing $Y_{\textrm{total}}$ is much better than separately quantizing $\hat{Y}_{\textrm{left}}$ and $\hat{Y}_{\textrm{right}}$.

\begin{figure}[t]
    \centering
    \includegraphics[width=0.8\linewidth]{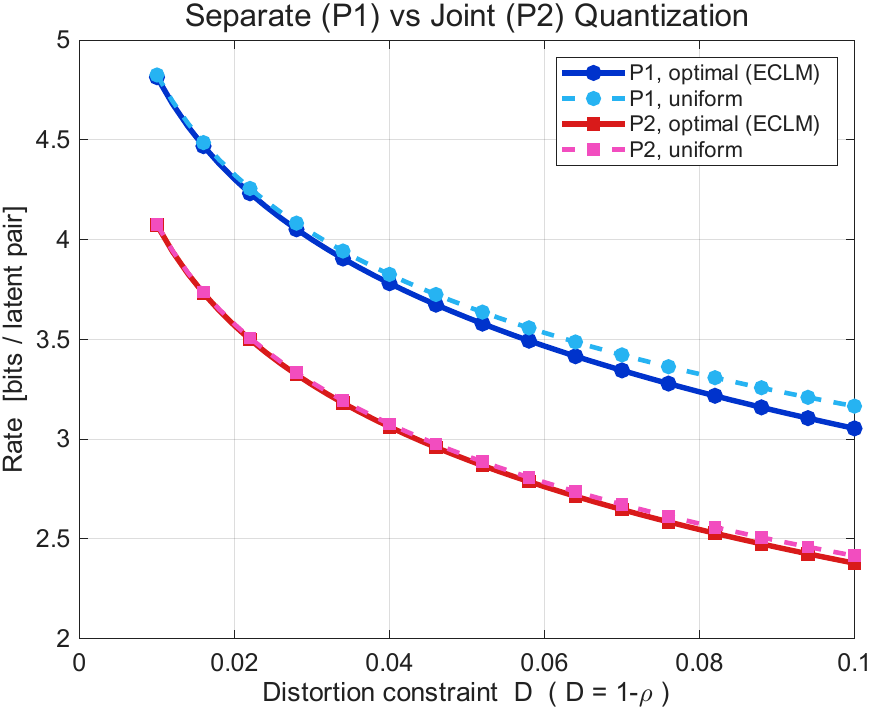}
    \caption{Numerical solution comparison between \textbf{P1} and \textbf{P2}.}\label{fig:ECLM_Quantization_Comparison}
    \vspace{-0.15in}
\end{figure}

\noindent\textbf{Numerical Comparison:}
To visualize the advantage of our proposed joint quantization framework, we show the numerical solution of \textbf{P1} and \textbf{P2} in Figure~\ref{fig:ECLM_Quantization_Comparison}. In this figure, ``optimal'' means quantization steps of each bin are constructed optimally by ECLM, and ``uniform'' means quantization step sizes are equally set under distortion constraints. The ``uniform'' results are derived by giving uniform quantization constraints to ECLM. 

In this figure, across all $D$ ranges, our joint quantization method consistently reduces bit rates by about $0.708$ and $0.749$ bits for the ``optimal'' and ``uniform'' cases, respectively. This gain arises from removing the redundant dimension that separate quantization unnecessarily stores to satisfy the per-view distortion constraints: Our merging module spends bits only on the single common component $Z_{1}$, whereas separate quantization quantizes both views even though the differential component is unnecessary under the distortion budget $D=1-\rho$. Thus, our joint quantization is better than the existing separate quantization from both optimal and widely used practical uniform quantization perspectives. Since the latent representations of a real stereo image pair contain a large number of such elements, this per-element saving should contribute to a substantial total rate reduction when compressing real images. Note that our method can be much better if better feature merging is found.

\noindent\textbf{Closed Form at High-Rate Regime:}
Although the gain cannot be presented as a closed form in general, we can derive a closed form under a high-rate regime since, with a high-rate approximation, entropy can be approximated directly without the CDF. The following theorem shows that our joint quantization framework strictly outperforms the existing separate quantization methods. Since uniform quantization becomes the optimal quantization in this regime by Gish-Pierce~\cite{gish1968asymptotically}, we only need to consider uniform quantization.

\begin{theorem}
\label{thm:joint_gain}
Suppose that the above assumptions hold and that we operate in the high-rate regime. Then, for $1-\rho \le D <  \frac{(1-\rho)\,\pi e}{6}\left(1+\sqrt{1-\frac{6}{\pi e}}\right)\approx 2.2(1-\rho)$,
\begin{align}
    &R_1(D) - R_2(D) \nonumber \\
    &\ge \frac{1}{2} \log_{2} \frac{\pi e\,(1-\rho)\,(2D-(1-\rho))}{6D^{2}} ~~ \text{[bits]}. \label{eq:joint_gain}
\end{align}
That is, the minimum bit rate required by joint quantization (\textbf{P2}) is strictly smaller than separate quantization (\textbf{P1}).
\end{theorem}
\begin{IEEEproof}
(Sketch) We compare the two rates under the high-rate approximation for uniform quantization. For separate quantization (\textbf{P1}), we evaluate the joint entropy when both views are quantized with a common step size meeting the distortion constraints. For joint quantization (\textbf{P2}), we evaluate the rate of the KLT-based feature merging module introduced above, whose step size for $Z_{1}$ is chosen to meet the per-view distortion budget with equality; this rate upper-bounds $R_2(D)$. Comparing the two rates yields \eqref{eq:joint_gain}. The full proof is provided in Appendix~\ref{app:proof}.
\end{IEEEproof}

As a concrete reference, at the boundary of the target regime $1-\rho=D$, the bound in \eqref{eq:joint_gain} guarantees a gain of at least $\tfrac{1}{2}\log_{2}\frac{\pi e}{6}\approx 0.254$ bits per latent element, regardless of the correlation level. Moreover, this closed-form bound is conservative: The high-rate approximation underestimates the entropy when the step size is not small compared to the spread of the source~\cite{gray1998quantization}, and this underestimation affects $R_1(D)$ much more than $R_2(D)$ since the step size $\sqrt{12D}$ is comparable to the standard deviation $\sqrt{1-\rho}$ of the differential direction of the joint source, while being much smaller than the standard deviation $\sqrt{1+\rho}$ of the merged component $Z_{1}$. Hence, the true gain of our joint quantization is even larger than \eqref{eq:joint_gain}, as confirmed by the numerical gains of $0.708$--$0.749$ bits in Figure~\ref{fig:ECLM_Quantization_Comparison}.

Notably, the gain analyzed in this section requires modifying only the quantization stage while the encoders, the decoders, and the entropy model remain unchanged. Hence, any existing neural compression model can enjoy this gain by adopting our modular feature merging and feature extraction blocks, which we design in the next section.

\section{Neural Joint Quantization Framework}
\label{sec:proposed method}

\begin{figure}
    \centering
    \includegraphics[width=0.8\linewidth]{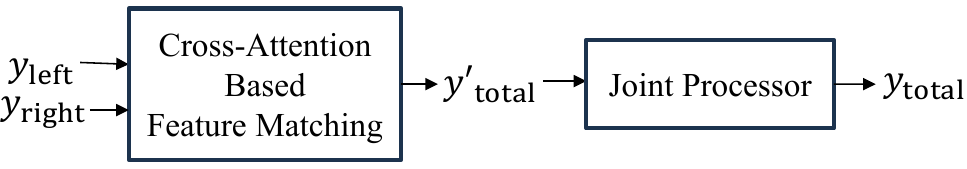}
    \caption{The proposed cross-attention-based feature-merging block.}\label{fig:feature_merging}
    \vspace{-0.15in}
\end{figure}

\begin{figure}
    \centering
    \includegraphics[width=0.8\linewidth]{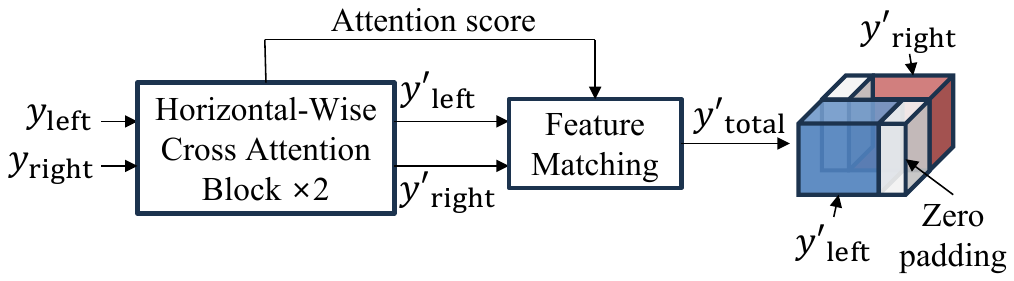}
    \caption{The proposed cross-attention-based feature matching block.}\label{fig:feature_matching}
    \vspace{-0.15in}
\end{figure}

\begin{figure}
    \centering
    \includegraphics[width=0.7\linewidth]{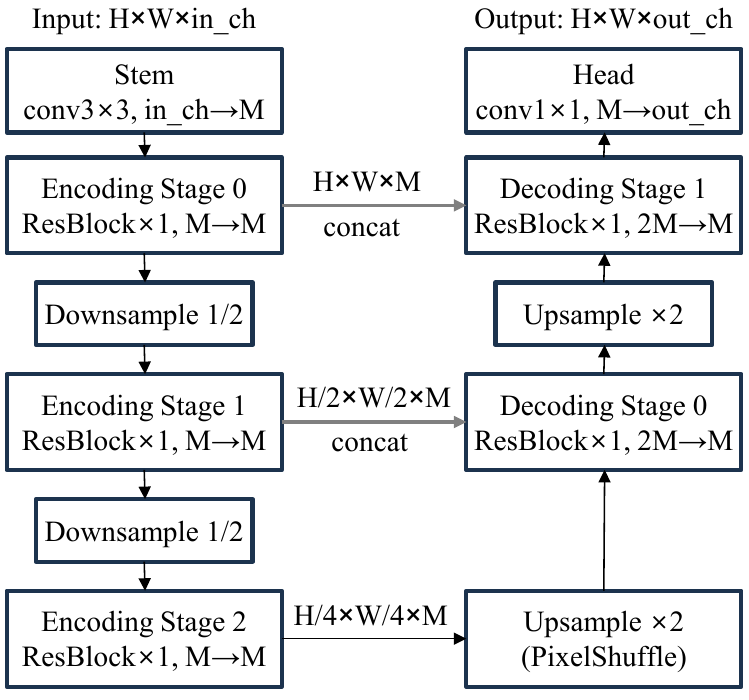}
    \caption{The proposed U-net-based feature refinement block.}\label{fig:mini_Unet}
    \vspace{-0.15in}
\end{figure}

As discussed in the previous subsection, our proposed joint quantization framework shown in Figure~\ref{fig:proposed_framework} is more efficient than the existing separate quantization approaches~\cite{deng2021deep,wodlinger2022sasic,zhai2022disparity,deng2023masic,liu2024bidirectional,lei2022deep}, since the introduced feature merging block eliminates the redundant dimension. However, unlike the analysis with the known Gaussian distribution, it is unclear how to merge the left and right features of a stereo image pair whose distribution is unknown. Moreover, it is also unclear how to reconstruct $\hat{x}_{\textrm{left}}$ and $\hat{x}_{\textrm{right}}$ from the quantized total feature $\hat{y}_{\textrm{total}}$.

To address these two issues, we design a learnable feature-merging block that merges the two features and two learnable feature extractors that recover left and right views, respectively, which are then embedded into the joint quantization framework. As shown in Figure~\ref{fig:proposed_framework}, our joint quantization framework comprises a compression path with encoders, a feature-merging block, a quantizer, and an entropy model, and a reconstruction path with feature extractors and decoders. When compressing a stereo image pair, the left and right images $x_{\textrm{left}}$ and $x_{\textrm{right}}$ are transformed into the latent features $y_{\textrm{left}}$ and $y_{\textrm{right}}$ by the left and right encoders. Then, instead of quantizing the two features separately, our feature-merging block merges them into a single total feature $y_{\textrm{total}}$ in two steps. First, $y_{\textrm{left}}$ and $y_{\textrm{right}}$ are matched and concatenated into a pre-total feature $y'_{\textrm{total}}$ via the cross-attention based feature matching, as shown in Figure~\ref{fig:feature_matching}. Then, $y'_{\textrm{total}}$ is refined into the total feature $y_{\textrm{total}}$ by the joint processor, as shown in Figure~\ref{fig:feature_merging}. Finally, $y_{\textrm{total}}$ is quantized into $\hat{y}_{\textrm{total}}$, and $\hat{y}_{\textrm{total}}$ is converted into binary bits for storage by the entropy model. Since the quantization is applied to the single merged feature, the lossy compression is performed jointly over the two views.

To reconstruct images, the quantized total feature $\hat{y}_{\textrm{total}}$ is first restored from the binary bits by the same entropy model. Then, our left and right feature extractors recover the view-specific features $\hat{y}_{\textrm{left}}$ and $\hat{y}_{\textrm{right}}$ from $\hat{y}_{\textrm{total}}$. Finally, the left and right decoders reconstruct the images $\hat{x}_{\textrm{left}}$ and $\hat{x}_{\textrm{right}}$ from $\hat{y}_{\textrm{left}}$ and $\hat{y}_{\textrm{right}}$, respectively.

To realize the feature-merging block and the feature extractors, we propose two building components: a cross-attention-based feature matching block and a U-net-based feature refinement block. The feature-merging block consists of the feature matching block followed by the joint processor, where the joint processor is an instance of the U-net-based feature refinement block. The left and right feature extractors are also instances of the same U-net-based feature refinement block. Therefore, it suffices to describe these two building components, which we detail in Sections~\ref{subsec:feature_matching} and~\ref{subsec:feature_refinement}, respectively.

Note that the remaining modules, i.e., the encoders, the decoders, and the entropy model, are not newly designed but are directly adopted from existing neural compression models. Specifically, the left and right encoders and decoders can be taken from any previous neural single or stereo image compression model~\cite{cheng2020learned,zou2022devil,he2022elic,liu2023learned,li2025learned,wodlinger2022sasic,zhang2023ldmic,wodlinger2024ecsic,liu2024bidirectional}, and the entropy model can be taken from any single image compression work~\cite{cheng2020learned,zou2022devil,he2022elic,liu2023learned,li2025learned}. Thus, with our proposed feature-merging block and feature extractors, any previous neural compression model can be turned into a strong joint quantization model. In the experiment section, we show that the performances of nine neural compression models, ranging from early to recent ones~\cite{cheng2020learned,zou2022devil,he2022elic,liu2023learned,li2025learned,wodlinger2022sasic,zhang2023ldmic,wodlinger2024ecsic,liu2024bidirectional}, are significantly enhanced when our joint quantization framework is applied to them.

\subsection{Cross-Attention Based Feature Matching}
\label{subsec:feature_matching}
\begin{figure}
    \centering
    \includegraphics[width=0.7\linewidth]{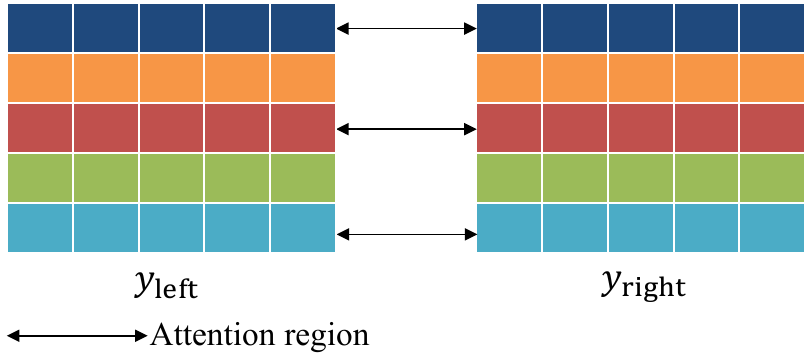}
    \caption{Horizontal-wise cross attention region.}\label{fig:attention_region}
    \vspace{-0.15in}
\end{figure}

As shown in Figure~\ref{fig:feature_matching}, our cross-attention based feature matching block transforms $y_{\textrm{left}}$ and $y_{\textrm{right}}$ into the pre-total feature $y'_{\textrm{total}}$ through three steps: (i) refining the two features and enhancing their correlations via horizontal-wise cross attention, (ii) estimating the horizontal disparity offset between the two features by reusing the cross attention scores, and (iii) aligning and concatenating the two features with the estimated disparity offset. To describe these steps in detail, we denote the height and width of the latent features by $H_y$ and $W_y$, to distinguish them from the image height $H$ and width $W$.

\smallskip
\noindent \textbf{Horizontal-Wise Cross Attention:} Since a stereo image pair is captured by two horizontally shifted cameras, the corresponding contents of the two views lie on the same horizontal line. Thus, instead of attending over all spatial positions, our cross attention treats each row of the features as an independent sequence and attends only within the same row, as shown in Figure~\ref{fig:attention_region}. Let $y_{\textrm{left}}[h] \in \mathbb{R}^{W_y \times C}$ be the $h$-th row of the left feature. For the left view, the query is computed from the left feature, while the key and value are computed from the right feature:
\begin{align*}
    Q_{h}&=\mathrm{LN}(y_{\textrm{left}})[h]W_{Q}, \\
    K_{h}&=\mathrm{LN}(y_{\textrm{right}})[h]W_{K}, \quad V_{h}=\mathrm{LN}(y_{\textrm{right}})[h]W_{V},
\end{align*}
where $\mathrm{LN}(\cdot)$ denotes the layer normalization and $W_{Q}$, $W_{K}$, $W_{V} \in \mathbb{R}^{C \times C}$ are learnable projection matrices. The attention score matrix of the $h$-th row is computed as follows.
\begin{align}
\label{eq:attention_score}
    A^{l2r}_{h} = \softmax \left( \frac{Q_{h}K_{h}^{\top}}{\sqrt{C}} \right) \in \mathbb{R}^{W_y \times W_y}
\end{align}
Then, the left feature is refined with the residual connection as $y_{\textrm{left}}[h] \leftarrow y_{\textrm{left}}[h] + A^{l2r}_{h}V_{h}W_{O}$, where $W_{O} \in \mathbb{R}^{C \times C}$ is a learnable output projection matrix. The right feature is refined symmetrically with the attention score matrix $A^{r2l}_{h}$, whose query is computed from the right feature and whose key and value are computed from the left feature. After the cross attention, each feature passes through a lightweight feed-forward sub-layer $y \leftarrow y + \mathrm{PW}(\mathrm{ReLU}(\mathrm{DW}(\mathrm{GN}(y))))$, where $\mathrm{GN}(\cdot)$, $\mathrm{DW}(\cdot)$, and $\mathrm{PW}(\cdot)$ denote the group normalization, the depthwise $3 \times 3$ convolution, and the pointwise $1 \times 1$ convolution, respectively. For simplicity of exposition, we describe the single-head case; the multi-head attention is used in practice, and the attention scores averaged over the heads are used in the following disparity estimation.

The horizontal direction constraint significantly reduces the computational cost. The standard cross attention treats all $H_y W_y$ positions as a single sequence, so its attention score computation requires $O(H_y^{2}W_y^{2}C)$ operations. In contrast, our horizontal-wise cross attention computes $H_y$ attention score matrices of size $W_y \times W_y$, which requires only $O(H_y W_y^{2}C)$ operations, i.e., an $H_y$-fold reduction. Despite this reduction, the directional constraint loses little information only since the cross-view correspondences in stereo images are concentrated along the horizontal direction.

\smallskip
\noindent \textbf{Cross-Attention Based Disparity Estimation:} The main novelty of our feature matching is that it estimates the horizontal disparity offset between the two views by reusing the attention scores in \eqref{eq:attention_score}. For a given row $h$, the attention score $A^{l2r}_{h}[w,k]$ indicates how strongly the left feature at column $w$ attends to the right feature at column $k$, i.e., it is the correlation measure that the network itself has learned. Since the two cameras are horizontally shifted, the content of the left view at column $w$ appears around column $w-\delta$ in the right view, where $\delta$ denotes the horizontal disparity offset at the feature level. Accordingly, the attention scores of the query column $w$ concentrate around the key column $w-\delta$. We capture this concentration via the soft-argmax, i.e., the expected matched column of the query column $w$: $\E^{l2r}_{h}[w] = \sum_{k=0}^{W_y-1} k \cdot A^{l2r}_{h}[w,k]$. By averaging the offsets between the query columns and their expected matched columns over all rows and columns, the disparity offset is estimated as
\begin{align*}
    \delta^{l2r} = \frac{1}{H_y W_y}\sum_{h=1}^{H_y}\sum_{w=0}^{W_y-1} \left( w - \E^{l2r}_{h}[w] \right).
\end{align*}
The opposite-direction estimate $\delta^{r2l}$ is computed symmetrically with the opposite sign, since the content of the right view appears at higher column indices in the left view, and the two estimates are averaged as $\delta=(\delta^{l2r}+\delta^{r2l})/2$ for a robust estimation.

Note that the attention scores $A^{l2r}_{h}$ and $A^{r2l}_{h}$ are already computed during the horizontal-wise cross attention. Thus, our disparity estimation requires only the weighted averaging of the computed scores, which takes $O(H_y W_y^{2})$ operations without any learnable parameters. This is in sharp contrast to the previous feature matching methods. The homography or disparity map estimation methods~\cite{deng2021deep,deng2023masic,zhai2022disparity} require additional deep learning models, which impose extra computational and memory burdens, and their pixel-level estimation results may differ from the feature-level correlations. The mean-squared-error-based methods~\cite{wodlinger2022sasic,huang2023learned,wodlinger2024ecsic,xia2025fcanet} measure the feature similarity with a hand-picked metric, and it is unclear whether a low mean-squared error itself implies high feature similarity. In contrast, our method measures the feature-level correlations directly with the similarity measure that the network itself has learned, without any additional model. To the best of our knowledge, our method is the first to estimate the horizontal disparity from the cross attention scores for feature matching.

\smallskip
\noindent \textbf{Feature Alignment and Merging:} As shown in Figure~\ref{fig:feature_matching}, we cascade two matching-guided cross attention blocks to progressively refine the features: The first block outputs the refined features and the disparity estimate $\delta_{1}$, and the second block further refines the features and outputs another estimate $\delta_{2}$, where each block rounds its estimate to an integer and clamps it to a valid range. Since $\delta_{2}$ is estimated from the features that are already refined once, the two estimates complement each other, and we use their average $\delta=\lfloor (\delta_{1}+\delta_{2})/2 \rfloor$ as the final disparity offset, where $\lfloor \cdot \rfloor$ denotes the floor operation. With the final $\delta$, the refined left and right features are aligned and concatenated into the pre-total feature $y'_{\textrm{total}} \in \mathbb{R}^{H_y \times (W_y+\delta) \times 2C}$ as follows.
\begin{align}
\label{eq:pre_total}
    y'_{\textrm{total}}[h,w,c]=
    \begin{cases}
        y_{\textrm{left}}[h,w,c], & \hspace{-0.9em} 0 \le w < W_y, c < C, \\
        y_{\textrm{right}}[h,w{-}\delta,c{-}C], & \hspace{-0.9em} \delta \le w, c \ge C, \\
        0, & \hspace{-0.9em} \text{otherwise}
    \end{cases}
\end{align}
That is, the left feature occupies the first $C$ channels at columns $[0,W_y)$, and the right feature occupies the last $C$ channels at columns $[\delta,W_y+\delta)$. Through this aligned concatenation, the right feature column $w-\delta$, which corresponds to the left feature column $w$, is placed at the same canvas column $w$. Hence, the features of the same scene content are located at the same spatial position across the two channel groups, and the subsequent joint processor, which consists of local convolution operations, can easily identify the shared information and discard the redundant dimension, as in extracting the common component in Section~\ref{subsec:advantage_of_joint_quantization}. The pre-total feature $y'_{\textrm{total}}$ is then refined into the total feature $y_{\textrm{total}}$ by the U-net-based joint processor, which we describe in the next subsection.

\subsection{U-net-based Feature Refinement Block}
\label{subsec:feature_refinement}

As shown in Figure~\ref{fig:mini_Unet}, we design a mini U-net as a common building block for the joint processor and the left and right feature extractors. The mini U-net consists of a multi-scale encoder, a decoder with skip connections, and residual blocks. Given an input feature $z$, a stem convolution first adjusts the channel size, and the encoder produces the multi-scale features $f_{1}$, $f_{2}$, and $f_{3}$ as follows.
\begin{align*}
    f_{1} = \mathrm{RB}_{1}(\mathrm{Conv}(z)),~~ f_{i} = \mathrm{RB}_{i}(\mathrm{Down}_{i}(f_{i-1})),~~ i \in \{2,3\}
\end{align*}
Here, $\mathrm{Down}_{i}(\cdot)$ is a stride-$2$ convolution with the ReLU activation that halves the spatial resolution, and $\mathrm{RB}_{i}(\cdot)$ is a residual block defined as follows.
\begin{align*}
    \mathrm{RB}(z) = z {+} \mathrm{PW}(\mathrm{ReLU}(\mathrm{Conv}_{3\!\times\!3}(\mathrm{ReLU}(\mathrm{PW}(z)))))
\end{align*}
Here, $\mathrm{PW}(\cdot)$ is the pointwise $1 \times 1$ convolution, and the two $\mathrm{PW}(\cdot)$ halve and restore the channel size, respectively. The decoder then progressively restores the spatial resolution by combining the upsampled features with the encoder features via the skip connections:
\begin{align*}
    g_{3} = f_{3},~~ g_{i} = \mathrm{RB}'_{i}([\mathrm{Up}_{i}(g_{i+1}), f_{i}]), ~~ i \in \{2,1\},
\end{align*}
where $\mathrm{Up}_{i}(\cdot)$ is a pixel-shuffle based upsampling~\cite{shi2016real}, $[\cdot,\cdot]$ denotes the channel-wise concatenation, and $\mathrm{RB}'_{i}(\cdot)$ is another residual block. The output feature is obtained from $g_{1}$ via a $\mathrm{Conv}_{1 \times 1}(\cdot)$ head. The mini U-net requires marginal computational resources: The bottleneck structure halves the channel size of the $3 \times 3$ convolutions, each stage contains a single residual block, and the features of the second and third stages are processed at $1/2$ and $1/4$ of the input spatial resolution, respectively.

This structure successfully meets the two requirements of feature merging and extraction. First, both tasks require a large receptive field. The estimated disparity offset $\delta$ is a single global offset, while the actual disparity varies over objects according to their depths; thus, residual misalignments remain after the alignment, and the zero-padded boundary regions in \eqref{eq:pre_total} should also be distinguished from the overlapping region. The multi-scale encoder exponentially enlarges the receptive field through the downsampling operations, so the mini U-net can aggregate such global context with only a few layers. Second, both tasks require preserving the fine details of the features, which directly affects the reconstruction quality. The skip connections deliver the full-resolution features of the encoder directly to the decoder, so the fine details are preserved without passing through the downsampled stages.

Based on these properties, the mini U-net serves the two roles of our framework. As the joint processor, it refines the pre-total feature $y'_{\textrm{total}} \in \mathbb{R}^{H_y \times (W_y+\delta) \times 2C}$ into the total feature $y_{\textrm{total}} \in \mathbb{R}^{H_y \times (W_y+\delta) \times C}$. Here, the channel reduction from $2C$ to $C$ is exactly where the feature merging occurs: Since the aligned positions of the two channel groups carry similar information in the overlapping region, the joint processor keeps the shared information once and discards the redundant dimension, as in extracting the common component in Section~\ref{subsec:advantage_of_joint_quantization}. As the left and right feature extractors, the mini U-nets recover the view-specific features from the stored quantized total feature $\hat{y}_{\textrm{total}}$. Specifically, the left and right windows are cropped from $\hat{y}_{\textrm{total}}$ as $\hat{y}_{\textrm{total}}[:,0\!:\!W_y,:]$ and $\hat{y}_{\textrm{total}}[:,\delta\!:\!W_y\!+\!\delta,:]$, respectively, by reversing the alignment in \eqref{eq:pre_total}, and each extractor refines the cropped window into $\hat{y}_{\textrm{left}} \in \mathbb{R}^{H_y \times W_y \times C}$ and $\hat{y}_{\textrm{right}} \in \mathbb{R}^{H_y \times W_y \times C}$ by restoring the view-specific details from the shared representation. Since the merging and the extraction demand the same capabilities, i.e., global context aggregation and detail preservation, the single mini U-net design successfully serves all three modules with marginal computational resources.

In practice, the disparity offset $\delta$ need not be stored as side information: The latent width $W_y$ is already known at the decoder from the input resolution and the downsampling factor of the model, so the decoder recovers $\delta$ directly from the width $W_y+\delta$ of the stored total feature $\hat{y}_{\textrm{total}}$. Hence, no additional bits are spent on signaling $\delta$.

\subsection{Loss Function Analysis}
\label{subsec:loss_analysis}
We now derive a tractable training loss for entropy-constrained image compression. Achieving the minimum achievable bit rate under the given distortion constraints is equivalent to minimizing the Lagrangian $H(\hat{Y}_{\textrm{total}}) + \E[\lambda_1 d_1 + \lambda_2 d_2]$, where $d_1=d(X_{\textrm{left}},\hat{X}_{\textrm{left}})$ and $d_2=d(X_{\textrm{right}},\hat{X}_{\textrm{right}})$, and $\lambda_1$ and $\lambda_2$ are the Lagrange multipliers corresponding to the distortion constraints $D_{\textrm{left}}$ and $D_{\textrm{right}}$, respectively. For simplicity, we set $D_{\textrm{left}}=D_{\textrm{right}}$, so that $\lambda_1=\lambda_2=\lambda$. Then the objective is upper-bounded as follows.
\begin{align}
    &H(\hat{Y}_{\textrm{total}}) + \E \left[ \lambda \left(d_1  +  d_2\right) \right] \notag\\
    =&\E \left[ -\log p(\hat{Y}_{\textrm{total}})+\lambda \left(d_1  +  d_2\right) \right] \notag\\
    \le & \E \left[-\log q(\hat{Y}_{\textrm{total}})+\lambda \left(d_1  +  d_2\right)\right], \label{eq:joint_loss}
\end{align}
where $p(\hat{Y}_{\textrm{total}})$ is the true distribution of $\hat{Y}_{\textrm{total}}$ and $q(\hat{Y}_{\textrm{total}})$ is the distribution estimated by the entropy model. The inequality follows from the non-negativity of the KL divergence, i.e., $\mathrm{KL}(p\|q) \ge 0$.

We adopt the tractable upper bound \eqref{eq:joint_loss} as the training loss of our framework: Minimizing it drives our joint quantization model toward the minimum achievable bit rate under the distortion constraints, and the bound becomes tight when the entropy model learns the exact distribution, i.e., $q(\hat{Y}_{\textrm{total}})=p(\hat{Y}_{\textrm{total}})$.

\section{Experiment} \label{sec:experiment}
\subsection{Experimental Setting}
\noindent \textbf{Baselines and Architectures:} We reimplement nine representative neural compression models, ranging from early to recent state-of-the-art methods~\cite{cheng2020learned,zou2022devil,he2022elic,liu2023learned,li2025learned,wodlinger2022sasic,zhang2023ldmic,wodlinger2024ecsic,liu2024bidirectional}, based on their original GitHub implementations and CompressAI~\cite{begaint2020compressai}. Among these nine models, five are single image compression methods~\cite{cheng2020learned,zou2022devil,he2022elic,liu2023learned,li2025learned}, and the remaining four are stereo and multi-view image compression methods~\cite{wodlinger2022sasic,zhang2023ldmic,wodlinger2024ecsic,liu2024bidirectional}. Except for SASIC and ECSIC~\cite{wodlinger2022sasic,wodlinger2024ecsic}, we follow each model's original architecture as provided in its GitHub implementation and adjust only the intermediate feature channel sizes to be similar, so that the comparison focuses on the architectural design without being confounded by large gaps in model size. Since most neural compression models use $4$ downsampling operations in the encoder and $4$ upsampling operations in the decoder~\cite{cheng2020learned,zou2022devil,he2022elic,liu2023learned,li2025learned,zhang2023ldmic,liu2024bidirectional}, we also adjust SASIC and ECSIC~\cite{wodlinger2022sasic,wodlinger2024ecsic} to use $4$ downsampling and upsampling operations and to have intermediate feature channel sizes similar to those of the other models. For a fair comparison, we fix the channel size $C$ of the latent feature $y$ to $192$ across all models.

After implementing the neural compression baselines, we extend them into joint quantization models using our proposed cross-attention based feature merging and left and right feature extraction blocks. For the single image compression models, we reuse their original entropy models, whereas for the stereo and multi-view image compression models, we use the recent entropy model from HPCM~\cite{li2025learned}. This is because the original entropy models of the stereo and multi-view image compression methods are designed for separate quantization with cross-view feature interaction, and thus they cannot be directly applied to our joint quantization framework, which entropy codes a single total feature. We set intermediate feature sizes of our proposed blocks same as the channel size $C$ of the latent feature $y$, i.e., $M=C$. The codes will be available at https://github.com/hansung-choi/NJQ.

\noindent \textbf{Training and Testing:} All models are trained and tested on a linux server with dual Intel Xeon E5-2650 v3 CPUs ($10$ cores in total) and NVIDIA Tesla P100 GPUs with $16$ GB of memory. For training, we use two P100 GPUs with DistributedDataParallel, where the per-GPU batch size is $1$, while inference is performed on a single GPU. We optimize the rate-distortion loss $R + \lambda D$, where the rate $R$ is the estimated total bits per pixel (bpp) required to store both the left and right images and the distortion $D$ is the average of the mean-squared errors between the original and the reconstructed images of the two views. By varying the Lagrange multiplier $\lambda$, we train each model at five quality levels with $\lambda \in \{0.0001, 0.0002, 0.0004, 0.0009, 0.0018\}$ to obtain its rate-distortion curve. We use the Adam optimizer with a learning rate of $10^{-4}$ for the model parameters and a separate Adam optimizer with a learning rate of $10^{-3}$ for the entropy model parameters, and we clip the gradient norm to $1.0$. Each model is trained for $85$ epochs, and the learning rate is decayed by a factor of $0.1$ at $80\%$ and $90\%$ of the total epochs via a multi-step scheduler. When testing, we measure the rate by the bpp and the distortion by the PSNR and SSIM.

\smallskip
\noindent \textbf{Indoor Scenario:} For the indoor scenario, we train on the InStereo2K~\cite{bao2020instereo2k} training set of $2{,}000$ stereo pairs and test on the InStereo2K test set of $50$ stereo pairs, whose stereo images have an original resolution of $860 \times 1080$ (height $\times$ width). During training, we randomly crop each stereo pair to a resolution of $512 \times 896$. During testing, we use the full-resolution images, each center-cropped so that its height and width are the largest multiples of $128$.

\smallskip
\noindent \textbf{Outdoor Scenario:} For the outdoor scenario, we train on the Cityscapes~\cite{cordts2016cityscapes} training set of $2{,}975$ stereo pairs and test on the Cityscapes, KITTI~2012~\cite{geiger2012kitti}, and KITTI~2015~\cite{menze2015object} test sets. The original image resolutions (height $\times$ width) are $1024 \times 2048$ for Cityscapes, approximately $376 \times 1241$ for KITTI~2012 with slightly varying height and width across images, and $375 \times 1242$ for KITTI~2015. During training, we randomly crop each stereo pair to a resolution of $512 \times 1024$. During testing, we use the full-resolution images, each center-cropped so that its height and width are the largest multiples of $128$. Since the Cityscapes test set contains many visually similar scenes and evaluating all of them is time-consuming, we select $30$ distinct scenes for testing, choosing the images whose indices are as far apart as possible to maximize scene diversity. KITTI~2012 and KITTI~2015 are used only for testing, with $195$ and $200$ test stereo pairs, respectively.

\subsection{Main Results}
\begin{figure*}
\centering
\includegraphics[width=0.5\linewidth]{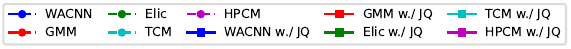}\\
\begin{multicols}{4}
\centering
\includegraphics[width=1.0\linewidth]{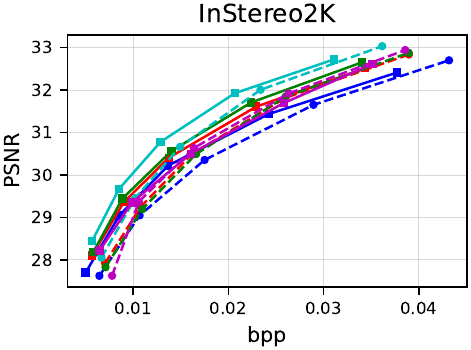}\\

\includegraphics[width=1.0\linewidth]{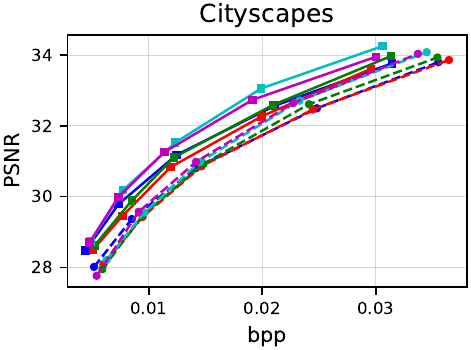}\\

\includegraphics[width=1.0\linewidth]{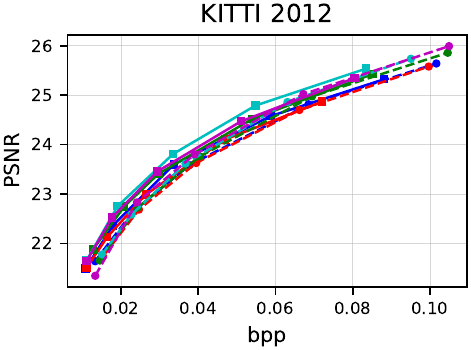}\\

\includegraphics[width=1.0\linewidth]{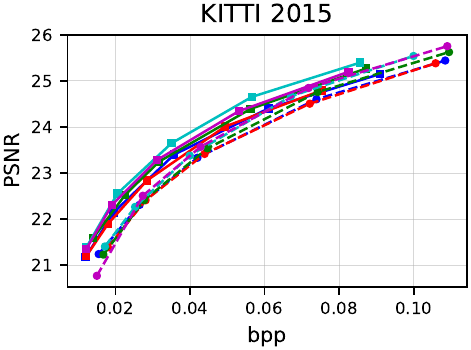}\\
\end{multicols}
\begin{multicols}{4}
\centering
\includegraphics[width=1.0\linewidth]{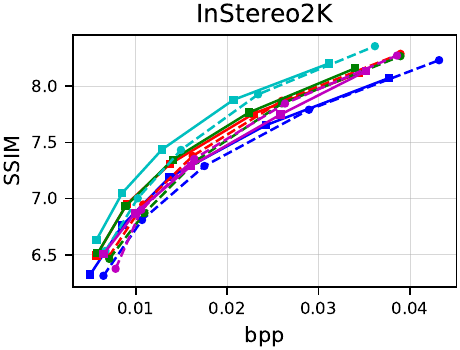}\\

\includegraphics[width=1.0\linewidth]{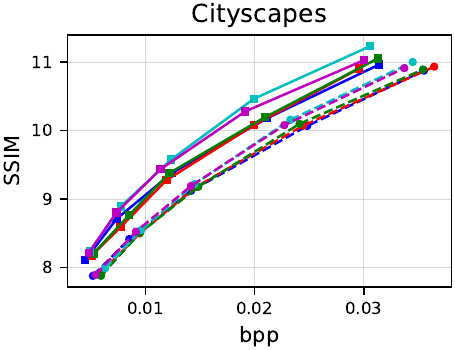}\\

\includegraphics[width=1.0\linewidth]{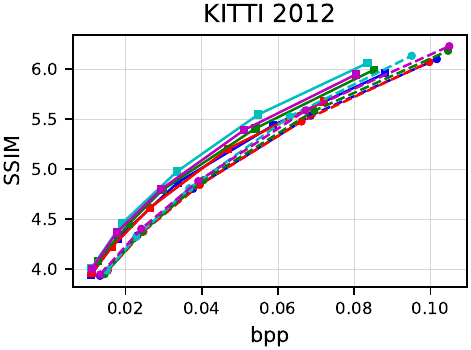}\\

\includegraphics[width=1.0\linewidth]{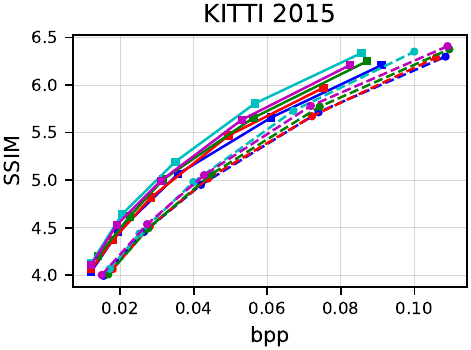}\\
\end{multicols}

\caption{PSNR and SSIM comparisons under different bpps for original models and their joint quantization extensions.}\label{fig:main_result}
\end{figure*}

\begin{table*}[t]
\centering
\caption{BD-Rate (\%) and BD-PSNR (dB) of the baseline models and their joint quantization extensions on the four stereo image datasets, computed with the BD metric using WACNN as the anchor. Here, ``w./ JQ'' denotes the joint quantization extension of the corresponding model, and ``N/A'' denotes an incomputable BD-PSNR.}
\label{tab:bd_psnr}
\scriptsize
\setlength{\tabcolsep}{3pt}
\begin{tabular}{l cc cc cc cc}
\toprule
Model & \multicolumn{2}{c}{InStereo2K} & \multicolumn{2}{c}{Cityscapes} & \multicolumn{2}{c}{KITTI~2012} & \multicolumn{2}{c}{KITTI~2015} \\
\cmidrule(lr){2-3}\cmidrule(lr){4-5}\cmidrule(lr){6-7}\cmidrule(lr){8-9}
 & BD-Rate (\%) $\downarrow$ & BD-PSNR (dB) $\uparrow$ & BD-Rate (\%) $\downarrow$ & BD-PSNR (dB) $\uparrow$ & BD-Rate (\%) $\downarrow$ & BD-PSNR (dB) $\uparrow$ & BD-Rate (\%)  $\downarrow$ & BD-PSNR (dB) $\uparrow$\\
\midrule
WACNN~\cite{zou2022devil} & 0.000 & 0.000 & 0.000 & 0.000 & 0.000 & 0.000 & 0.000 & 0.000 \\
GMM~\cite{cheng2020learned} & -10.434 & 0.303 & 3.715 & -0.107 & 3.310 & -0.063 & 1.756 & -0.036 \\
Elic~\cite{he2022elic} & -8.555 & 0.254 & 1.598 & -0.038 & -1.414 & 0.035 & -1.947 & 0.051 \\
TCM~\cite{liu2023learned} & -22.153 & 0.694 & -2.725 & 0.106 & -4.247 & 0.091 & -6.896 & 0.162 \\
HPCM~\cite{li2025learned} & -11.010 & 0.374 & -4.712 & 0.149 & -5.708 & 0.116 & -6.531 & 0.145 \\
SASIC~\cite{wodlinger2022sasic} & 725.758 & N/A & 918.815 & N/A & 450.216 & N/A & 389.947 & N/A \\
ECSIC~\cite{wodlinger2024ecsic} & 41.110 & -1.250 & 36.761 & -1.137 & 32.848 & -0.611 & 23.691 & -0.519 \\
BiSIC~\cite{liu2024bidirectional} & 184.892 & -3.741 & 214.862 & -8.175 & 94.004 & -2.301 & 83.995 & -2.160 \\
LDMIC~\cite{zhang2023ldmic} & 29.617 & -0.829 & 48.006 & -1.316 & 61.990 & -1.090 & 59.715 & -1.177 \\
\midrule
WACNN w./ JQ & -16.101 & 0.421 & -21.666 & 0.705 & -8.273 & 0.162 & -15.968 & 0.356 \\
GMM w./ JQ & -22.279 & 0.655 & -14.640 & 0.466 & -4.291 & 0.079 & -14.777 & 0.332 \\
Elic w./ JQ & -25.762 & 0.783 & -19.023 & 0.627 & -12.266 & 0.255 & -19.974 & 0.477 \\
TCM w./ JQ & -35.876 & 1.171 & -31.236 & 1.112 & -19.762 & 0.435 & -27.394 & 0.689 \\
HPCM w./ JQ & -14.981 & 0.434 & -29.306 & 1.018 & -15.287 & 0.319 & -23.367 & 0.560 \\
SASIC w./ JQ & -21.635 & 0.626 & -26.977 & 0.923 & -9.857 & 0.194 & -18.149 & 0.414 \\
ECSIC w./ JQ & -17.557 & 0.488 & -24.546 & 0.821 & -7.794 & 0.145 & -15.675 & 0.338 \\
BiSIC w./ JQ & -23.800 & 0.696 & -30.263 & 1.050 & -8.798 & 0.171 & -18.604 & 0.432 \\
LDMIC w./ JQ & -24.413 & 0.724 & -27.688 & 0.951 & -8.554 & 0.163 & -18.665 & 0.422 \\
\bottomrule
\end{tabular}
\end{table*}

\begin{table*}[t]
\centering
\caption{Same as Table~\ref{tab:bd_psnr}, but with BD-SSIM (dB) instead of BD-PSNR (dB). Here, ``N/A'' denotes an incomputable BD-SSIM.}
\label{tab:bd_ssim}
\scriptsize
\setlength{\tabcolsep}{3pt}
\begin{tabular}{l cc cc cc cc}
\toprule
Model & \multicolumn{2}{c}{InStereo2K} & \multicolumn{2}{c}{Cityscapes} & \multicolumn{2}{c}{KITTI~2012} & \multicolumn{2}{c}{KITTI~2015} \\
\cmidrule(lr){2-3}\cmidrule(lr){4-5}\cmidrule(lr){6-7}\cmidrule(lr){8-9}
 & BD-Rate (\%) $\downarrow$ & BD-SSIM (dB) $\uparrow$ & BD-Rate (\%) $\downarrow$ & BD-SSIM (dB) $\uparrow$ & BD-Rate (\%) $\downarrow$ & BD-SSIM (dB) $\uparrow$ & BD-Rate (\%) $\downarrow$ & BD-SSIM (dB) $\uparrow$\\
\midrule
WACNN~\cite{zou2022devil} & 0.000 & 0.000 & 0.000 & 0.000 & 0.000 & 0.000 & 0.000 & 0.000 \\
GMM~\cite{cheng2020learned} & -14.060 & 0.154 & 0.775 & -0.011 & 1.449 & -0.015 & 0.139 & 0.001 \\
Elic~\cite{he2022elic} & -9.550 & 0.101 & 0.657 & -0.007 & -0.511 & 0.007 & -1.593 & 0.021 \\
TCM~\cite{liu2023learned} & -24.718 & 0.290 & -4.501 & 0.079 & -4.053 & 0.046 & -7.206 & 0.093 \\
HPCM~\cite{li2025learned} & -9.368 & 0.112 & -4.973 & 0.079 & -4.148 & 0.045 & -6.044 & 0.074 \\
SASIC~\cite{wodlinger2022sasic} & 721.333 & N/A & 781.966 & N/A & 390.993 & N/A & 340.996 & N/A \\
ECSIC~\cite{wodlinger2024ecsic} & 42.957 & -0.415 & 26.635 & -0.418 & 15.895 & -0.161 & 11.048 & -0.134 \\
BiSIC~\cite{liu2024bidirectional} & 142.942 & -1.101 & 181.861 & -3.343 & 77.289 & -1.113 & 68.548 & -1.071 \\
LDMIC~\cite{zhang2023ldmic} & 18.227 & -0.194 & 41.137 & -0.546 & 49.433 & -0.447 & 48.854 & -0.508 \\
\midrule
WACNN w./ JQ & -11.705 & 0.108 & -24.860 & 0.437 & -13.583 & 0.149 & -20.440 & 0.261 \\
GMM w./ JQ & -22.407 & 0.245 & -21.807 & 0.380 & -14.092 & 0.147 & -22.689 & 0.288 \\
Elic w./ JQ & -23.504 & 0.263 & -23.678 & 0.422 & -17.071 & 0.198 & -24.521 & 0.332 \\
TCM w./ JQ & -35.528 & 0.432 & -34.440 & 0.663 & -23.448 & 0.283 & -31.106 & 0.440 \\
HPCM w./ JQ & -10.268 & 0.111 & -32.627 & 0.610 & -20.348 & 0.235 & -27.534 & 0.373 \\
SASIC w./ JQ & -18.231 & 0.188 & -32.110 & 0.597 & -17.865 & 0.190 & -24.939 & 0.316 \\
ECSIC w./ JQ & -11.865 & 0.116 & -29.298 & 0.535 & -17.905 & 0.196 & -23.479 & 0.299 \\
BiSIC w./ JQ & -20.807 & 0.223 & -35.925 & 0.684 & -19.477 & 0.206 & -28.045 & 0.367 \\
LDMIC w./ JQ & -23.176 & 0.256 & -33.531 & 0.630 & -19.617 & 0.215 & -28.488 & 0.378 \\
\bottomrule
\end{tabular}
\end{table*}

\smallskip
\noindent \textbf{PSNR and SSIM Results:} We evaluate the rate-distortion performance with the Bj{\o}ntegaard delta (BD) metric~\cite{barman2024bj}, using WACNN~\cite{zou2022devil} as the common anchor. The BD-Rate is the average bitrate difference at the same quality, and the BD-PSNR (or BD-SSIM) is the average quality difference at the same bitrate, so a negative BD-Rate and a positive BD-PSNR or BD-SSIM directly indicate the bitrate saved and the quality gained. When the performance gap is so large that the two curves share no overlapping bitrate range, only the BD-Rate is available and we mark the quality metric as N/A. Since SSIM is concentrated near $1$ in the high-quality regime, we convert it to a dB scale via $\mathrm{SSIM}_{\mathrm{dB}} = -10\log_{10}(1-\mathrm{SSIM})$ to make the small differences distinguishable.

Figure~\ref{fig:main_result} plots the PSNR and SSIM against the bpp for the original models and their joint quantization extensions, and Table~\ref{tab:bd_psnr} and Table~\ref{tab:bd_ssim} summarize the corresponding BD results in PSNR and SSIM. As the curves of the joint quantization extensions consistently lie above those of the original models, every one of the nine models achieves a clearly negative BD-Rate once it is transformed into a joint quantization model on all four datasets and in both metrics; that is, our framework improves the compression performance without a single exception. In PSNR, the BD-Rate reductions over the anchor are $14.98\%$--$35.88\%$ on InStereo2K, $14.64\%$--$31.24\%$ on Cityscapes, $4.29\%$--$19.76\%$ on KITTI~2012, and $14.78\%$--$27.39\%$ on KITTI~2015, with similarly large reductions in SSIM, as shown in Table~\ref{tab:bd_ssim}.

These consistent gains confirm the two claims of our paper. First, as analyzed in Section~\ref{subsec:advantage_of_joint_quantization}, the joint quantization framework reduces the redundant dimension that separate quantization stores unnecessarily, so replacing the separate quantization of any model with our framework directly yields the uniform BD-Rate reductions observed above. Second, the gains show that our proposed feature-merging blocks and feature extractors realize this framework appropriately on real stereo images and can wrap any neural compression model.

\begin{table*}[t]
\centering
\caption{Complexity of the baseline models and their joint quantization extensions, measured on the Cityscapes test set. Here, ``w./ JQ'' denotes the joint quantization extension of the corresponding model, and ``N/A'' denotes values that could not be measured.}
\label{tab:complexity}
\scriptsize
\setlength{\tabcolsep}{3pt}
\begin{tabular}{l ccccccccc}
\toprule
Metric & WACNN~\cite{zou2022devil} & GMM~\cite{cheng2020learned} & Elic~\cite{he2022elic} & TCM~\cite{liu2023learned} & HPCM~\cite{li2025learned} & SASIC~\cite{wodlinger2022sasic} & ECSIC~\cite{wodlinger2024ecsic} & BiSIC~\cite{liu2024bidirectional} & LDMIC~\cite{zhang2023ldmic} \\
\midrule
GFLOPs & 1260.17 & 1430.57 & 1173.43 & 3049.30 & 2319.64 & 2870.38 & N/A & 5263.72 & 1279.35 \\
Storage (MB) & 85.50 & 71.52 & 71.43 & 174.61 & 80.38 & 42.62 & 98.34 & 252.20 & 54.44 \\
Peak Mem.\ (MB) & 989.88 & 396.76 & 349.75 & 1948.38 & 624.38 & 2397.68 & N/A & 1276.50 & 818.31 \\
Mparams & 22.40 & 16.91 & 18.24 & 45.77 & 21.07 & 11.17 & 25.78 & 66.11 & 12.43 \\
ms/image & 270.08 & 185.01 & 275.47 & 957.00 & 536.16 & 386.88 & 138.99 & 667.50 & 180.55 \\
\midrule
GFLOPs w./ JQ & 1378.07 & 1375.95 & 1054.02 & 2647.44 & 1530.91 & 3803.89 & N/A & 3791.12 & 2081.31 \\
Storage (MB) w./ JQ & 140.84 & 126.86 & 126.76 & 229.95 & 135.71 & 161.71 & 194.12 & 218.65 & 153.72 \\
Peak Mem.\ (MB) w./ JQ & 995.50 & 402.38 & 354.38 & 1954.19 & 642.94 & 2372.97 & N/A & 1110.38 & 824.52 \\
Mparams w./ JQ & 36.90 & 31.41 & 32.74 & 60.28 & 35.58 & 42.39 & 50.89 & 57.32 & 40.30 \\
ms/image w./ JQ & 260.01 & 179.33 & 255.41 & 851.52 & 377.99 & 554.58 & 324.51 & 590.79 & 347.48 \\
\bottomrule
\end{tabular}
\end{table*}

\smallskip
\noindent \textbf{Complexity Analysis:} We measure the complexity along five axes on the Cityscapes test set. The Mparams counts the trainable parameters and the model storage size is the total size of the parameters and buffers; the GFLOPs and the peak memory are measured for a single forward pass over a stereo pair with the DeepSpeed FLOPs profiler~\cite{rasley2020deepspeed} and \texttt{torch.cuda.max\_memory\_allocated}, respectively; and the latency (ms/image) is the GPU-synchronized encoding and decoding time per stereo pair. For ECSIC, the GFLOPs and the peak memory are marked N/A, since its custom structure is incompatible with the profiler hooks\footnote{ECSIC's attention modules pass the \texttt{torch.einsum} operands packed in a list, a legacy convention unsupported by the DeepSpeed profiler. We leave the original code unmodified and mark both metrics as N/A, since modifying the internals of a baseline may alter its computational behavior and compromise the fairness of the comparison.}; the other three metrics, which do not rely on the profiler, are still reported.

As shown in Table~\ref{tab:complexity}, our joint quantization extension is also advantageous in complexity. The separate quantization scheme of the baselines runs the entropy model twice, once for each view, whereas our framework runs it only once on the single total feature, and this saving outweighs the extra cost of the lightweight matching and refinement blocks. Consequently, the GFLOPs, the peak memory, and the latency are reduced or kept comparable after the extension. For example, the GFLOPs of HPCM and BiSIC drop from $2319.64$ and $5263.72$ to $1530.91$ and $3791.12$, and the latency of HPCM and TCM drops from $536.16$ and $957.00$ to $377.99$ and $851.52$ ms/image, while the peak memory is essentially unchanged, e.g., from $989.88$ to $995.50$ MB for WACNN. The only overhead is a moderate increase in the parameters and the storage, e.g., from $22.40$ M and $85.50$ MB to $36.90$ M and $140.84$ MB for WACNN, but this is a fixed cost independent of the image resolution and is well justified by the large rate-distortion gains and the reduced per-image computation.

\subsection{Ablation Study}

\begin{table*}[t]
\centering
\caption{Ablation study of our framework applied to the WACNN model. Each row changes exactly one component of the full model (WACNN w./ JQ), and the BD-Rate (\%) and BD-PSNR (dB) are computed with the BD metric using WACNN as the anchor. Here, ``N/A'' denotes an incomputable BD-Rate, i.e., the performance drop is so large that the curves share no overlapping PSNR range.}
\label{tab:ablation}
\scriptsize
\setlength{\tabcolsep}{3pt}
\begin{tabular}{l cc cc cc cc}
\toprule
Model & \multicolumn{2}{c}{InStereo2K} & \multicolumn{2}{c}{Cityscapes} & \multicolumn{2}{c}{KITTI~2012} & \multicolumn{2}{c}{KITTI~2015} \\
\cmidrule(lr){2-3}\cmidrule(lr){4-5}\cmidrule(lr){6-7}\cmidrule(lr){8-9}
 & BD-Rate (\%) $\downarrow$ & BD-PSNR (dB) $\uparrow$ & BD-Rate (\%) $\downarrow$ & BD-PSNR (dB) $\uparrow$ & BD-Rate (\%) $\downarrow$ & BD-PSNR (dB) $\uparrow$ & BD-Rate (\%) $\downarrow$ & BD-PSNR (dB) $\uparrow$\\
\midrule
WACNN~\cite{zou2022devil} & 0.000 & 0.000 & 0.000 & 0.000 & 0.000 & 0.000 & 0.000 & 0.000 \\
\textbf{WACNN w./ JQ (Ours)} & \textbf{-16.101} & \textbf{0.421} & \textbf{-21.666} & \textbf{0.705} & \textbf{-8.273} & \textbf{0.162} & \textbf{-15.968} & \textbf{0.356} \\
\midrule
w./ single matcher & -13.085 & 0.335 & -19.011 & 0.607 & -7.727 & 0.146 & -14.639 & 0.314 \\
w./ triple matcher & -15.561 & 0.419 & -20.396 & 0.660 & -6.551 & 0.124 & -13.392 & 0.289 \\
w./ MSE matching & -26.609 & 0.784 & -20.374 & 0.656 & -6.963 & 0.127 & -12.903 & 0.271 \\
w./ average fusion & -5.319 & 0.132 & -14.984 & 0.469 & -0.495 & 0.005 & -8.702 & 0.178 \\
w./o feature extractor & N/A & -8.023 & N/A & -4.578 & N/A & -3.935 & N/A & -3.399 \\
\bottomrule
\end{tabular}
\end{table*}

To verify the effect of our proposed framework and blocks, we ablate the full model, WACNN w./ JQ, by changing or removing exactly one component at a time, as summarized in Table~\ref{tab:ablation}. The full model uses two cross-attention matchers, a mini U-net joint processor, and the left and right feature extractors. \emph{w./ single matcher} and \emph{w./ triple matcher} use one and three cross-attention matchers instead of two, respectively. \emph{w./ MSE matching} removes the cross-attention matchers and estimates the disparity offset with the SASIC-style mean-squared error search~\cite{wodlinger2022sasic,huang2023learned,wodlinger2024ecsic,xia2025fcanet}. \emph{w./ average fusion} replaces the mini U-net joint processor with a parameter-free averaging, where the overlapping columns of the two aligned features are merged by element-wise averaging and the non-overlapping columns are copied directly, so the total feature is formed without any learned fusion. \emph{w./o feature extractor} removes the left and right feature extractors, so the windows cropped from the quantized total feature are directly used as $\hat{y}_{\textrm{left}}$ and $\hat{y}_{\textrm{right}}$ without any refinement. Since the BD metric uses WACNN as the anchor, a lower BD-Rate and a higher BD-PSNR indicate a more effective component.

\smallskip
\noindent \textbf{Number of matchers:} Two matchers achieve the best BD-Rate on all four datasets, e.g., $-16.101\%$ on InStereo2K, whereas the single matcher consistently underperforms it, e.g., $-13.085\%$, since a single cross-attention pass cannot fully refine and align the two views. Stacking a third matcher does not help and even hurts on three datasets, e.g., $-6.551\%$ versus $-8.273\%$ on KITTI~2012, as the extra pass brings diminishing returns while accumulating the rounding error of the integer disparity estimates. Thus, two matchers are the sweet spot.

\smallskip
\noindent \textbf{Effectiveness of joint processor:} Replacing the mini U-net joint processor with the parameter-free overlap averaging severely degrades the performance, e.g., from $-16.101\%$ to $-5.319\%$ on InStereo2K and from $-8.273\%$ to $-0.495\%$ on KITTI~2012, since the averaging neither resolves the residual misalignment left after the single global disparity offset nor learns to merge the views while discarding the redundant dimension. This confirms that the learned mini U-net fusion is essential for the feature merging.

\smallskip
\noindent \textbf{Effectiveness of feature extractor:} Removing the feature extractors collapses the performance below even the anchor, yielding negative BD-PSNR such as $-8.023$ dB on InStereo2K, with the BD-Rate incomputable as the curves no longer share an overlapping PSNR range. This shows that the feature extractors are indispensable for recovering the view-specific details from the shared total feature.

\smallskip
\noindent \textbf{Cross-attention matching versus MSE matching:} On the indoor InStereo2K, whose scenes have simple and regular patterns, the pixel-level MSE search estimates the disparity reliably and even surpasses our matching ($-26.609\%$ versus $-16.101\%$). On the more complex and diverse outdoor scenes, however, the MSE matching consistently falls behind ours, e.g., $-20.374\%$ versus $-21.666\%$ on Cityscapes and $-12.903\%$ versus $-15.968\%$ on KITTI~2015, because our matching measures the feature-level correlation directly with the learned attention scores and thus stays effective for complex patterns. We emphasize that this strong indoor result of the MSE matching does not diminish our contribution, since the MSE matching is merely an alternative matcher \emph{inside} our joint quantization framework; the gains over the separate quantization baselines, and thus the novelty of the first practical joint quantization model, hold regardless of which matcher is used.

\section{Conclusion} \label{sec:conclusion}

In this paper, we propose a joint quantization framework for neural compression of stereo images. Although existing methods jointly process the two views to exploit inter-view redundancy, the quantization, where information loss occurs, is still performed separately on each view's latent representation without considering the other, so overlapping information is quantized redundantly. Through an analysis of a correlated Gaussian source, we show that joint quantization strictly outperforms separate quantization, eliminating this redundant dimension while satisfying the same distortion constraint. Motivated by this result, our framework merges the left and right features into a single total feature, jointly quantizes it, and recovers the view-specific features from the quantized total feature during decoding. To realize our framework on real stereo images, we design a feature-merging block and view-specific feature extractors. Using these blocks, any existing neural compression model can be transformed into a joint quantization model. Across nine models and four stereo image datasets, our framework consistently improves the compression performance.

Our framework is not limited to two views. Since it only merges correlated features into a single total feature and extracts the per-source features back, it naturally extends to general multi-view image compression and to video compression, where consecutive frames are correlated sources along the temporal axis with even larger redundancy. As the redundant dimension wasted by separate quantization exists in any multi-source compression problem, our framework opens a new and practical research direction for jointly compressing correlated data.

\appendices
\section{Proof of Theorem~\ref{thm:joint_gain}}
\label{app:proof}

The proof proceeds in three steps. First, we evaluate the minimum rate $H(\hat{Y}_{\textrm{left}},\hat{Y}_{\textrm{right}})$ required by separate quantization, i.e., we solve \textbf{P1} in \eqref{eq:P1}. Then, we evaluate the rate of the KLT-based feature merging module introduced in Section~\ref{subsec:advantage_of_joint_quantization}, which gives an upper bound on \textbf{P2} in \eqref{eq:P2}. Finally, we show that jointly quantizing two views strictly outperforms separate quantization, thereby completing the proof.

Throughout, we use the following high-rate approximation result: For a source $Z$ and its quantized one $\hat{Z}$ using a uniform scalar quantizer with step size $\Delta$, the quantization error $Z - \hat{Z}$ is approximately uniform on $[-\Delta/2,\Delta/2]$ with MSE $\Delta^{2}/12$, and the entropy of $\hat{Z}$ is
\begin{align}
\label{eq:high_rate}
    H(\hat{Z}) \approx h(Z) - n\log_{2}\Delta,
\end{align}
where $h(\cdot)$ denotes the differential entropy~\cite[Theorem~8.3.1]{cover1999elements} and $n$ denotes the dimension of source $Z$.

\smallskip
\noindent\textbf{Step 1: Rate of separate quantization.}
In the framework of separate quantization, $Y_{\textrm{left}}$ and $Y_{\textrm{right}}$ are quantized by uniform scalar quantizers with a common step size $\Delta$. As information loss occurs at the quantizer, with $\Delta^{2}/12=D$, the step size is $\Delta=\sqrt{12D}$. The differential entropy of the jointly Gaussian source is
\begin{align*}
    h(Y_{\textrm{left}},Y_{\textrm{right}}) = \tfrac{1}{2}\log_{2}\!\big((2\pi e)^{2}(1-\rho^{2})\big).
\end{align*}
Applying the high-rate approximation in \eqref{eq:high_rate} to the quantizer with per-dimension step $\Delta=\sqrt{12D}$, we can see that the bit representation requires 
\begin{align}
\label{eq:rate_separate}
    H(\hat{Y}_{\textrm{left}},\hat{Y}_{\textrm{right}}) &\approx h(Y_{\textrm{left}},Y_{\textrm{right}}) - 2\log_{2}\Delta \notag\\
    &= \tfrac{1}{2}\log_{2}\frac{(2\pi e)^{2}(1-\rho^{2})}{(12D)^{2}}.
\end{align}

\smallskip
\noindent\textbf{Step 2: Rate of the KLT-based feature merging.}
Recall the feature merging module in Section~\ref{subsec:advantage_of_joint_quantization}: The two views are merged into the common component $Y_{\textrm{total}}=Z_{1}\sim\mathcal{N}(0,1+\rho)$, and the differential component $Z_{2}\sim\mathcal{N}(0,1-\rho)$ is discarded by setting $\hat{Z}_{2}=\E[Z_{2}]=0$, which incurs $\mathrm{MSE}(Z_{2})=1-\rho$ without spending any bits. Since the per-view MSE decomposes as $\mathrm{MSE}(Y_{\textrm{left}})=\mathrm{MSE}(Y_{\textrm{right}})=\tfrac{1}{2}\big(\mathrm{MSE}(Z_{1})+\mathrm{MSE}(Z_{2})\big)$, quantizing $Z_{1}$ with a step size $\Delta_{1}$ chosen to meet the per-view distortion budget with equality,
\begin{align*}
    \frac{\Delta_{1}^{2}/12 + (1-\rho)}{2} = D,
\end{align*}
gives $\Delta_{1} = \sqrt{12\,(2D-(1-\rho))}$, which is feasible in the target regime since $2D-(1-\rho)\ge D>0$.

By \eqref{eq:high_rate}, the rate of this scheme is
\begin{align}
\label{eq:rate_z1}
    H(\hat{Z}_{1}) &\approx h(Z_{1}) - \log_{2}\Delta_{1} \notag\\
    &= \tfrac{1}{2}\log_{2}\frac{2\pi e(1+\rho)}{12\,(2D-(1-\rho))}.
\end{align}

\smallskip
\noindent\textbf{Step 3: The rate reduction.}
As \eqref{eq:rate_z1} is an upper bound on $R_2$, it holds that
\begin{align}
R_1 - R_2 &\ge \eqref{eq:rate_separate} - \eqref{eq:rate_z1} \\
&\approx \tfrac{1}{2}\log_{2}\frac{\pi e\,(1-\rho)\,(2D-(1-\rho))}{6D^{2}}, \label{eq:saved_rate}
\end{align}
which is positive for $1-\rho \le D < \frac{(1-\rho)\,\pi e}{6}\left(1+\sqrt{1-\frac{6}{\pi e}}\right)\approx 2.2(1-\rho)$ where the upper limit is the larger root obtained by setting the argument of the logarithm in \eqref{eq:saved_rate} equal to one. This implies that introducing an appropriate feature merging module and jointly quantizing the merged latent strictly outperforms the separate quantization scheme.

\end{document}